\documentclass[dvips]{acta}
\usepackage{supertabular,lscape,epsfig}
\usepackage{amssymb}
\usepackage{amsmath}
\usepackage[T1]{fontenc}

\SetPages{0}{0}

\SetVol{76}{2026}

\usepackage{lmodern}

\newcommand{\BY}{\boldsymbol{y}}
\newcommand{\BZ}{\boldsymbol{z}}
\newcommand{\BW}{\boldsymbol{w}}
\newcommand{\BV}{\boldsymbol{v}}
\newcommand{\BL}{\boldsymbol{\lambda}}

\newcommand{\BB}{\mathbf{B}}

\newcommand{\BM}{\mathbf{M}}
\newcommand{\MA}{\mathcal{A}}
\newcommand{\MD}{\mathcal{D}}
\newcommand{\ME}{\mathcal{E}}

\newcommand{\MSUN}{M_{\odot}}
\newcommand{\LSUN}{L_{\odot}}

\newcommand{\LTEF}{\log(T_{\rm eff})}

\newcommand{\mFig}[1]{Fig.~\ref{fig:#1}}
\newcommand{\mEq}[1]{Eq.~(\ref{eq:#1})}

\begin{document}

\begin{Titlepage}

\Title{Eigenfrequency sensitivity to boundary placement in stellar pulsation calculations}

\Author{Zalewski, J.}
{Independent researcher \\
e-mail: jan.zalewski.a2@gmail.com}

\end{Titlepage}

\Abstract{
We derive an adjoint formulation for the sensitivity of complex eigenfrequencies of linear nonadiabatic stellar pulsations to infinitesimal displacements of the inner and outer boundaries. The formulation applies also to frequency dependent boundary conditions and holds the equilibrium structure and frequency normalization fixed. We specialize the general expressions to boundary conditions defined through eigenvectors of the local dispersion relation. The resulting complex derivatives measure the sensitivity of the excitation rate and oscillation frequency separately, while their normalized magnitudes provide relative sensitivity measures. Applications to radial pulsations of a low mass post-AGB envelope demonstrate decreasing inner-boundary sensitivity with increasing truncation depth and appreciable outer-boundary sensitivity persisting to low surface optical depths. Comparison with a previously derived sensitivity probe distinguishes the response to boundary displacement from that to prescribed perturbations of the pulsation matrix. Truncated-envelope calculations with beat Cepheid parameters also exhibit outer-boundary sensitivity, although its quantitative dependence requires verification with a deeper inner boundary. The diagnostics can be evaluated from a computed eigenmode and its adjoint without repeating the eigenmode calculation at displaced boundaries.

}
{stars: oscillations, stars: AGB and post-AGB, instabilities}

\section{Introduction}
Stellar pulsation calculations require boundary conditions at the inner and outer limits of the pulsation region. In envelope calculations the inner boundary replaces the omitted stellar interior, while the outer boundary terminates the description of the atmosphere. The computed eigenfrequencies may depend on both the adopted boundary conditions and the positions at which they are imposed. Assessing this dependence is therefore part of determining whether the chosen pulsation region is adequate for the intended application.

The importance of envelope truncation has been demonstrated for different classes of pulsating stars. Buchler (2008) examined the dependence of beat Cepheid periods and period ratios on the depth of the inner boundary, showing that the envelope approximation can limit their use in metallicity determinations. At the outer boundary, Wood and Olivier (2014) examined luminous stellar envelopes extending to different surface optical depths. Their calculations revealed substantial dependence of strange-mode periods on the atmospheric extent, as well as changes in growth rates. These studies illustrate that the required extent of a pulsation calculation depends on the mode and on the quantity whose accuracy is sought.

Boundary dependence can be investigated by repeating pulsation calculations with different boundary positions and comparing the resulting eigenfrequencies. A complementary approach is to evaluate the local sensitivity to boundary displacement directly from a computed mode. Such a diagnostic describes the first-order response of the eigenfrequency and can indicate where additional calculations with displaced boundaries would be useful.

In Zalewski (2026h) we derived an adjoint formulation for eigenfrequency sensitivity to prescribed perturbations of the linear nonadiabatic pulsation equations, including the frequency dependence of the boundary conditions. The associated sensitivity kernels and cumulative probes describe the response to perturbations within the pulsation region. Here we consider displacement of the endpoints themselves. We derive expressions for the complex eigenfrequency derivatives with respect to the inner and outer boundary positions, allowing the responses of the oscillation frequency and excitation rate to be examined separately. The equilibrium structure and frequency normalization are held fixed in these derivatives.

The derivation is formulated for general boundary matrices, allowing dependence on both position and eigenfrequency, and is then specialized to boundary conditions defined through eigenvectors of the local dispersion relation. We illustrate the resulting diagnostics using radial pulsations of low-mass post-AGB envelopes and compare their information with that provided by the previously introduced sensitivity probe. We also examine truncated-envelope calculations with beat Cepheid parameters as an example at lower luminosity-to-mass ratio. The purpose is to quantify the response to boundary displacement for an adopted boundary prescription.

\section{Eigenfrequency sensitivity to boundary position}
In Zalewski (2026h) we have formulated the sensitivity of pulsation eigenfrequency ($\sigma$) to perturbations of the pulsation matrix $\BM$ including the reaction of boundary conditions ($\BB$) to the change in $\sigma$. Here we will examine the sensitivity of the eigenfrequency to the infinitesimal change in the position of the boundary without explicitly perturbing the matrix $\BM$.

Introducing $x=\ln(r/R_{\odot})$ as the independent variable and $\BY$ as the vector of pulsational variables (we use Dziembowski 1977 notation) the pulsation equation may be written as
\begin{equation}
	\BY'=\BM\BY,
\label{eq:BasicEq}
\end{equation}
with boundary conditions applied at both ends of the pulsation region 
\begin{equation}
	\BB_e(x_e,\sigma)\BY_e=0, \qquad e \in \{{\rm b},{\rm s}\},
\label{eq:BoundaryB}
\end{equation}
where the indices ${\rm b}$ and ${\rm s}$ denote the inner and outer boundary respectively. 

The eigenfrequency is complex, $\sigma=\gamma+i\nu$, with real part describing the excitation rate and imaginary part the oscillation frequency and $\BM$ describes nonadiabatic pulsation equations. In what follows we will also need adjoint solution $\BZ$ to \mEq{BasicEq} given by
\begin{equation}
	\BZ'=-\BM^\dagger\BZ.
	\label{eq:AdjointEq}
\end{equation}

Let $\BY_1$ and $\BY_2$ be two independent solutions of \mEq{BasicEq}
satisfying the surface boundary conditions, and let $\BY_{b,1}$ and
$\BY_{b,2}$ denote their values at the inner boundary. At an eigenfrequency,
the vanishing of the pulsation determinant (Zalewski 2026a, Sects.~3.5--3.6)
allows us to choose a linear combination of the rows of $\BB_b$,
\[
\BZ_b^\dagger=\BL_b^\dagger\BB_b,
\]
such that $\BZ_b\ne0$ and $\BZ_b^\dagger\BY_{b,j}=0$ for $j=1,2$.
We use $\BZ_b$ as the initial value for the outward integration of
\mEq{AdjointEq}. Since each product $\BZ^\dagger\BY_j$ is constant
along the envelope, $\BZ_s^\dagger$ is orthogonal to both independent
solutions admitted at the surface. It can therefore be written as
$\BZ_s^\dagger=\BL_s^\dagger\BB_s$. Thus at either endpoint we have
$\BZ_e^\dagger=\BL_e^\dagger\BB_e$, as in Eq.~(7) of Zalewski (2026h).

In order to obtain expressions for the sensitivity of eigenfrequency to a change in the position of the boundary of pulsation region (see also Eq.~(13) in Zalewski 2026h) we will assume that the position of the boundary is parametrized using a parameter $q$ to be $x_e(q)$. By allowing the boundary to move the solution of the \mEq{BasicEq} will also change, thus $\BY_e$ becomes implicit function of $q$. Differentiating the boundary condition \mEq{BoundaryB} it is obtained that
\begin{equation}
	\BB_e \BY_{e,q}+\BB_{e,\sigma}\BY_e\sigma_{q}+(\BB_{e,x}+\BB_e\BM_e)\BY_e \frac{d x_e}{d q}=0,
	\label{eq:EndpointEq}
\end{equation}
where
\[
\BY_{e,q}\equiv \left.\left(\frac{\partial \BY}{\partial  q}\right)\right|_{x=x_e}.
\]
The equilibrium structure and the frequency normalization $\Omega_0$ are held fixed when differentiating with respect to the boundary position. 

By defining (see also Zalewski 2026h)
\begin{equation}
	\begin{aligned}
	P_e&=\BL_e^\dagger (\BB_{e,x}+\BB_e \BM_e)\BY_e, \\
	Q_e&=\BL^\dagger_e\BB_{e,\sigma}\BY_e,
	\end{aligned}
	\label{eq:formulaP}
\end{equation}
we can rewrite \mEq{EndpointEq} by multiplying it by $\BL^\dagger_e$ and using \mEq{formulaP} to obtain
\begin{equation}
	\BZ^\dagger_e\BY_{e,q}+Q_e\sigma_q+P_e\frac{d x_e}{d q}=0.
	\label{eq:formulaP2}
\end{equation}
Evaluating this equation at the boundaries of the pulsation region and taking the difference of the surface and bottom values gives
\begin{equation}
   	\bigl[\BZ^\dagger\BY_q\bigr]_{x_b}^{x_s}=-(Q_s-Q_b)\sigma_q+P_b\frac{dx_b}{dq}-P_s\frac{dx_s}{dq}.
	\label{eq:dsdx}
\end{equation}
The same endpoint difference is obtained from pulsation equations. At a fixed $x$ the matrix $\BM$ depends on $q$ only through $\sigma$. Differentiating \mEq{BasicEq} with respect to $q$ and using the adjoint \mEq{AdjointEq} it is obtained that
\begin{equation}
	\frac{d}{dx}\bigl(\BZ^\dagger\BY_q\bigr)=\sigma_q\BZ^\dagger\BM_\sigma\BY.
	\label{eq:derivzy}
\end{equation}
Integrating \mEq{derivzy} over the unperturbed interval $[x_b,x_s]$ and substituting into \mEq{dsdx} it is obtained that
\begin{equation}
	\MD\frac{d\sigma}{dq}=P_b\frac{dx_b}{dq}-P_s\frac{dx_s}{dq},
	\label{eq:sensitivityEq}
\end{equation}
where
\begin{equation}
\MD=\int_{x_b}^{x_s}\BZ^\dagger\BM_\sigma\BY\, dx+Q_s-Q_b.
\label{eq:eqD}
\end{equation}
This is the same denominator as in Eq.~(12) in Zalewski (2026h).

We now move one endpoint according to $x_e(q)=x_e(0)+q$ while keeping the other fixed. Then, provided that $\MD\neq0$, the evaluation of \mEq{sensitivityEq} at $q=0$ gives
\begin{equation}
	\begin{aligned}
		K_b=\frac{d \sigma}{d x_b}&=\frac{P_b}{\MD}, \\
		K_s=\frac{d \sigma}{d x_s}&=-\frac{P_s}{\MD}.
	\end{aligned}
	\label{eq:dsigmadx}
\end{equation}

The \mEq{dsigmadx} describe the sensitivity of the eigenfrequency to an infinitesimal change in the location of the boundary of the pulsation region. The dimensional eigenfrequency sensitivity is $d\omega/dx_e=\Omega_0K_e$.

A derived quantity $k$ defined as
\begin{equation}
	\begin{aligned}
		k_b&=\left|\frac{K_{\rm b}}{\sigma}\right|, \\
		k_s&=\left|\frac{K_{\rm s}}{\sigma}\right|,
	\end{aligned}
	\label{eq:ksmall}
\end{equation}
may also be used to determine the relative sensitivity of eigenfrequency to changes in boundary placement.

\subsection{Boundary conditions based on the local dispersion relation}
To evaluate $P_{\rm e}$ and $Q_{\rm e}$ in \mEq{formulaP}, the derivatives of the boundary matrix $\BB_{\rm e}$ with respect to position and eigenfrequency are required. Here we derive the corresponding expressions for boundary conditions based on the local dispersion relation, as adopted at both boundaries in Zalewski (2026a). The derivation follows the approach used in Section 2.1 of Zalewski (2026h) for the frequency derivatives of these boundary matrices.

For boundary conditions based on local dispersion relation the admissible subplane is determined by the right eigenvectors corresponding to the accepted selector (see Zalewski 2026a). The remaining, complementary subplane determines the excluded eigenvectors. The rows of $\BB_e$ are made of the conjugated and transposed left eigenvectors representing the excluded branches. The admitted right eigenvectors span a subspace invariant under $\BM_e$. Hence $\BM_e\BY_e$ also belongs to the admitted subspace, and $\BB_e\BM_e\BY_e=0$.

In what follows all quantities and their derivatives are evaluated at the endpoint $x=x_e$, with the endpoint subscript omitted for brevity.

The right and left eigenvectors of the local dispersion relation at the boundary of the pulsation region are given by
\[
\BM\BV_j=k_j\BV_j,\quad \BW_j^\dagger\BM=k_j\BW_j^\dagger,\quad \BW_j^\dagger\BV_i=\delta_{ji}.
\]
Here $k_j$ is the eigenvalue of $\BM_e$ for branch $j$. The index $j\in\ME$ labels an excluded branch and $i\in\MA$ an admitted branch.

Differentiating the relation involving the left eigenvector with respect to $x$ at fixed $\sigma$ at a given boundary, and then multiplying on the right by $\BV_i$, gives
\[
\BW_{j,x}^\dagger\BM\BV_i+\BW_j^\dagger\BM_x\BV_i
=k_{j,x}\BW_j^\dagger\BV_i+
k_j\BW_{j,x}^\dagger\BV_i.
\]

Since for $j\in\ME$ and $i\in\MA$ the biorthogonal product of the vectors $\BW_j^\dagger$ and $\BV_i$ vanishes this equation simplifies to
\[
\BW_{j,x}^\dagger\BV_i=\frac{\BW_j^\dagger\BM_x\BV_i}{k_j-k_i},
\]
where it is assumed that for $i\in\MA$ and $j\in\ME$ the eigenvalues of $\BM_e$ satisfy $k_j\neq k_i$. Adopting the same transformations as in Eqs.~(17) and (18) in Zalewski (2026h) it is derived that
\[
P_e=\sum_{j\in\ME}\sum_{i\in\MA}\left(\BZ^\dagger\BV_j\right)\left(\BW_i^\dagger\BY\right)\frac{\BW_j^\dagger\BM_x\BV_i}{k_j-k_i}.
\]
The expression for $Q_e$ is obtained by replacing $\BM_x$ with $\BM_\sigma$, as in Zalewski (2026h). The quantities $P_b$ and $P_s$ give the numerators in \mEq{dsigmadx}, while $Q_s-Q_b$ enters in the denominator in \mEq{eqD}. These expressions give the eigenfrequency sensitivity to infinitesimal boundary displacements when the boundary conditions are defined through the local dispersion relation.

\section{Application to post-AGB and beat Cepheid models}

We apply the obtained formulae for the sensitivity of the oscillation eigenfrequency to a low mass post-AGB star's envelope with $M=0.539 \MSUN$, $L=1856 \LSUN$ and $\LTEF=3.8$, and to a beat Cepheid of luminosity $L=3422 \LSUN$, mass $M=5.93 \MSUN$ and temperature $\LTEF=3.777$. The lower-luminosity post-AGB model extends our earlier investigations to an envelope with a substantially smaller luminosity to mass ratio. Its luminosity is comparable to that of the adopted beat Cepheid model, while its much lower mass provides a contrasting envelope structure. These two models are used to illustrate the boundary sensitivity diagnostics under different stellar conditions. The mass and luminosity of the post-AGB model was chosen using Paczy\'nski (1970) relation for helium burning post-AGB stars. The beat Cepheid parameters are adopted from Buchler (2008) to examine the sensitivity of the first-overtone and fundamental mode eigenfrequencies to the placement of boundary in the context of his investigation of envelope truncation. 

For the post-AGB model we examine the eigenfrequency sensitivity of fundamental mode eigenfrequency to the position of the inner boundary of the pulsation region, followed by analysis of eigenfrequency sensitivity to the position of the outer boundary. The fundamental mode is the only excited radial mode found for this model. We subsequently examine the sensitivity of the fundamental mode and first overtone eigenfrequencies in the beat Cepheid model.

\subsection{Inner-boundary sensitivity in a post-AGB model}
Using our linear pulsation code (Zalewski 2026b) it is possible to examine the effect of shifts in inner boundary by changing the value of the $\texttt{RC1}$ parameter or by explicitly setting the inner boundary layer. In the former case the inner boundary is frequency dependent. By setting the inner boundary to occur at different radii it is possible to study the effect of depth of inner boundary on eigenfrequency and eigenmode behavior. 

The pulsation calculations were performed using the outer boundary selector $(3,4)$ corresponding to two slow branches of local dispersion relation at the outer boundary, while the selector for the lower boundary used was $(1,3)$ which corresponds to one fast branch and one slow (see Zalewski 2026a). With the inner boundary selector of this form it is possible to set the inner boundary in regions where the mode amplitude has not decayed yet as the selector admits propagating wave type behavior. 

We have computed envelope model assuming surface density of $\log(\rho_s)=-12$. For the analyzed envelope model the hydrogen and helium ionization zones occupy range of $\tilde{x}\equiv x/\ln{10}=(1.2, 1.6)$ while the maximum of opacity in the Z-bump occurs near $\tilde{x}=0.76$.

\begin{figure}[htb]
	\includegraphics{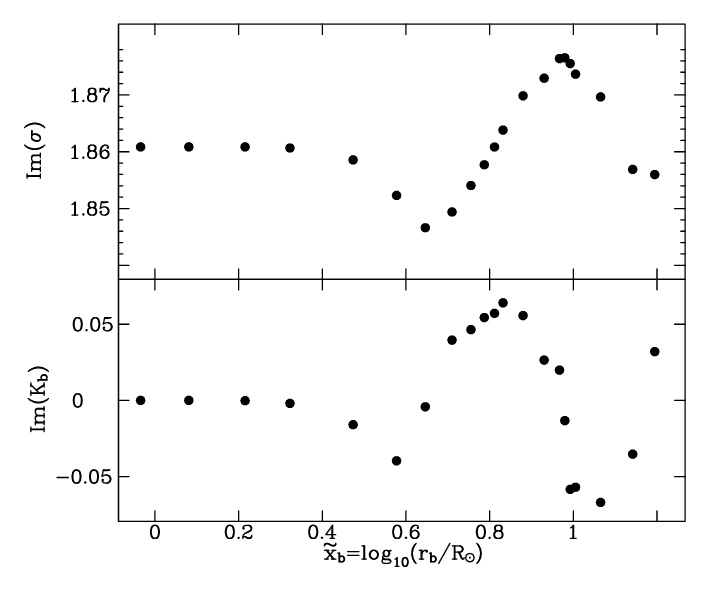}
	\FigCap{Upper panel - the dependence of nondimensional pulsation frequency $\Im(\sigma)$ on the location of the inner boundary for the post-AGB envelope mode while keeping the outer boundary fixed. Lower panel - the dependence of the corresponding imaginary part of frequency sensitivity, $\Im(K_{\rm b})$, on the bottom boundary placement. Both quantities stabilize deep in the envelope, below the Z-bump, at $\tilde{x}_b\approx 0.3$.}
	\label{fig:Fig1}
\end{figure} 

In \mFig{Fig1} the sensitivity to the placement of the lower boundary, given by $\Im(K_{\rm b})$ in \mEq{dsigmadx} is shown alongside the actual imaginary part of the eigenfrequency, $\Im(\sigma)$, computed for the truncated envelope.  As may be seen both quantities show substantial sensitivity if the inner boundary is placed in the outer regions of the envelope, close to or above the Z-bump. The two curves show similar variability.

From \mFig{Fig1} it is seen that the $\Im(K_{\rm b})$ may be used to determine the extent of the pulsation region required for the pulsation period to stabilize. In case of the examined F mode this region starts below $\tilde{x}\approx 0.3$, well below the Z-bump. 

\begin{figure}[htb]
	\includegraphics{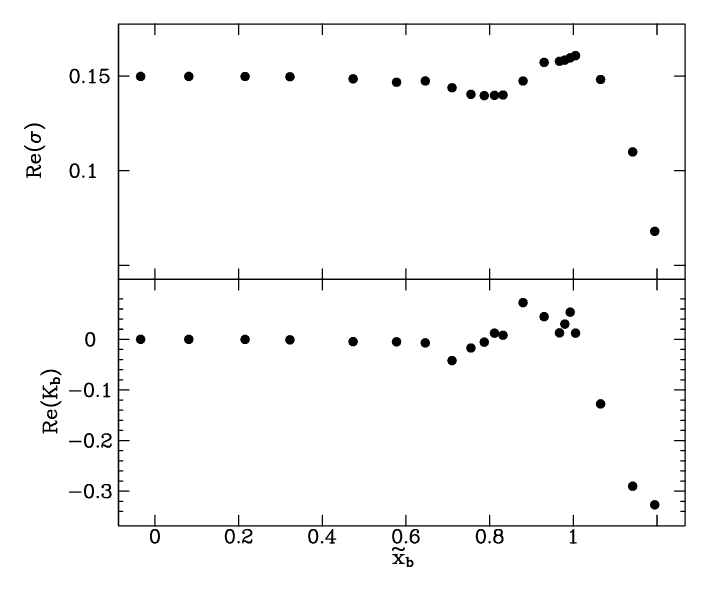}
	\FigCap{Upper panel - the dependence of excitation rate $\gamma$ on the location of the inner boundary for the post-AGB envelope mode while keeping the outer boundary fixed. Lower panel - the dependence of the corresponding real part of frequency sensitivity, $\Re(K_{\rm b})$, on the bottom boundary placement. Both quantities stabilize at $\tilde{x}_b\approx 0.6$.}
	\label{fig:Fig2}
\end{figure} 
 
In \mFig{Fig2} the sensitivity of the excitation rate $\gamma$ on the position of the inner boundary is shown for the same mode as in \mFig{Fig1}. Similarly as for the pulsation frequency ($\nu$) the excitation rate $\gamma$ as well as $\Re(K_b)$ show similar sensitivity to the placement of the inner boundary. However unlike the $\nu$ the excitation rate becomes weakly sensitive to the placement of boundary higher in the envelope, just below the maximum Z-bump region. 

\begin{figure}[htb]
	\includegraphics{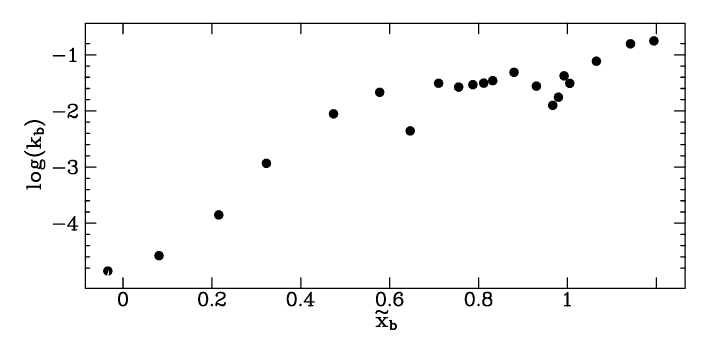}
	\FigCap{The dependence of the logarithmic sensitivity of eigenfrequency ($\log(k_b)$) on the position of the inner boundary $\tilde{x}_b$. For $\tilde{x}<0.4$ the sensitivity decreases rapidly as the boundary moves inward.}
	\label{fig:Fig3}
\end{figure}

For practical applications, $k_b$ measures the magnitude of the relative eigenfrequency response per unit relative displacement of the inner boundary. Its logarithm, shown in \mFig{Fig3} for the same fundamental mode, makes small sensitivities easier to distinguish.

From \mFig{Fig3} it may be seen that for the fundamental mode the mode eigenfrequency changes little when the inner boundary of the pulsation region is placed at or below $\tilde{x}=0.4$. For $\tilde{x}=0.3$ the relative sensitivity is $\sim 10^{-3}$ while for $\tilde{x}\approx 0.17$ it falls to $10^{-4}$. By computing the $k_b$ for a given eigenmode it may be verified whether the inner boundary for the mode is placed sufficiently deep so as not to have effect on the eigenfrequency. Alternatively, this quantity may be used as an indicator of the eigenfrequency sensitivity to the inner boundary position.

\subsection{Outer-boundary sensitivity in a post-AGB model}
The influence of the position of the outer boundary on the eigenfrequency is also often examined. Wood and Olivier (2014) in their analysis of strange pulsation modes in luminous stars examined the changes to mode's eigenfrequency when the outer boundary was placed at the optical depth $\tau$ ranging from $10^{-2}$ to $10^{-8}$.

\begin{figure}[htb]
	\includegraphics{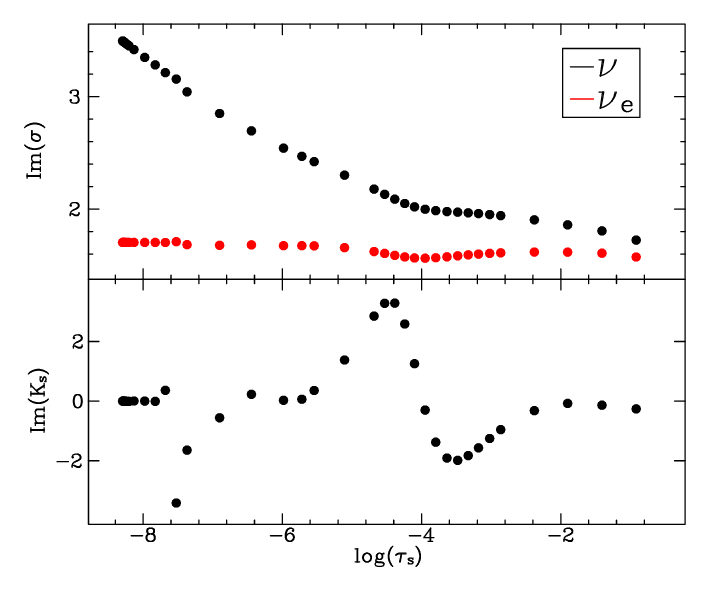}
	\FigCap{Upper panel - the dependence of nondimensional pulsation frequency $\nu=\Im(\sigma)$ on the optical depth at the outer boundary for the post-AGB envelope mode while keeping the inner boundary fixed; red - frequency $\nu_{e}$ scaled by common $\Omega_e$. Lower panel - the dependence of the corresponding imaginary part of frequency sensitivity, $\Im(K_{\rm s})$, on the outer boundary. The nondimensional pulsation frequency increases with decreasing surface density due to the decrease of $\Omega_0$. The $\Im(K_{\rm s})$ approaches zero for surface densities smaller than $3\cdot 10^{-19} {\rm g/cm^3}$, corresponding to $\tau_s\approx 1.5\cdot10^{-8}$.}
	\label{fig:Fig4}
\end{figure} 

In order to examine the sensitivity of eigenfrequency to the placement of the outer boundary it is necessary to consider models extending far out into the atmosphere. In our case the optical depth at the outer layer is assumed to be given by one pressure scale height of gas above the surface, and thus we adopt $\tau_{s}=\kappa_{\rm es}^{\rm full}\rho_sH_{\rm p,gas}$, where $H_{\rm p,gas}$ is the gas pressure scale height and the electron scattering opacity is computed for a fully ionized gas. We use this relation to relate surface density $\rho_s$ to surface optical depth $\tau_s$.

Motivated by the examination of outer boundary placement by Wood and Olivier (2014), we construct a sequence of envelope models with fixed mass, luminosity, and effective temperature, but decreasing surface density $\rho_s$, corresponding to decreasing optical depth at the outermost layer. We computed a series of envelope models parametrized by the surface density covering a range $\log(\rho_s)=[-11, -19]$. This corresponds for our model to $\log(\tau_{s})$ ranging from $-0.9$ to $-8.3$. In order to reach to low densities we have supplemented the OPAL table of Iglesias and Rogers (1996) for Grevesse and Noels (1993) heavy element mixture for $X=0.7$ and $Z=0.02$ with Ferguson et al. (2005) tables for low temperatures and extended the $R$ range of the resulting table to cover surface densities as low as $10^{-19} \rm {g/cm^3}$ by computing electron scattering opacity and using following extrapolation formula
\[
\kappa_{\rm ext}(T,R)=\kappa_{\rm es}(T,R)+[\kappa_{\rm tab}(T,R_0)-\kappa_{\rm es}(T,R_0)]\left(\frac{R}{R_0}\right)^{1/2}, \quad R<R_0,
\]
where $T_6=T/10^6$ and $R=\rho/T_6^3$ are the ordinates used in the opacity tables, and $R_0=10^{-8}$. The electron scattering opacity is given by
\[
\kappa_{\rm es}=\sigma_T\frac{n_e(T,\rho)}{\rho}.
\] 
We are assuming LTE and radiative diffusion at the low densities as we are primarily interested in the first order dynamical effect of extending the outer envelope on pulsation frequency. Treatment of supergiant pulsations with radiative transfer in the atmosphere was described by Zalewski (1991) and Aikawa (2008, 2010).

We follow the selected fundamental mode along this sequence and evaluate $K_s$ and $k_s$, defined by \mEq{dsigmadx} and \mEq{ksmall}, for each model. These quantities describe the response to an infinitesimal displacement of the outer pulsation boundary while holding that model's equilibrium structure and frequency normalization fixed. They therefore provide local sensitivity measures for each model, rather than derivatives along the sequence of equilibrium models.

In \mFig{Fig4} the fundamental mode frequency $\nu$ is shown for a sequence of models parametrized by the optical thickness at the outermost layer. The surface radius for the shown sequence increases by a factor of $1.4$, thus the mean density of the model in the sequence decreases with decreasing $\tau_s$ and the nondimensional frequency increases. In order to enable comparison of the change of pulsation frequency along the model sequence a common frequency unit $\Omega_e$ determined from effective radius $R_{\rm eff}$ computed from blackbody relation for the model sequence luminosity and effective temperature was computed. Since for the sequence the model mass is fixed then the nondimensional frequency increase is mainly caused by increasing model surface radius. We have therefore introduced effective eigenfrequency measured relative to $\Omega_e$ and related it to $\sigma$ as $\sigma_e=\sigma \Omega_0/\Omega_e$. The pulsation frequency in common units of $\Omega_e$ is shown in \mFig{Fig4} as $\nu_e=\Im(\sigma_e)$.

While both plots of frequency look smooth and the effective frequency is nearly constant the lower panel plot of the sensitivity $K_s$ shows substantial fluctuations - near $\log(\tau_s)\approx -4.5$ and then near $-8.2$. These fluctuations in sensitivity reflect mode structure changes within the sequence of envelopes. With the increase of the extent of the atmosphere (regions above the H ionization zone) the mode maximum amplitude shifts to progressively higher regions in the atmosphere and the mode also restructures. As a result even though the density in the atmosphere is low and decreases in the sequence the mode dynamics in the outermost regions plays role and reflects in the changes of the sensitivity.

\begin{figure}[htb]
	\includegraphics{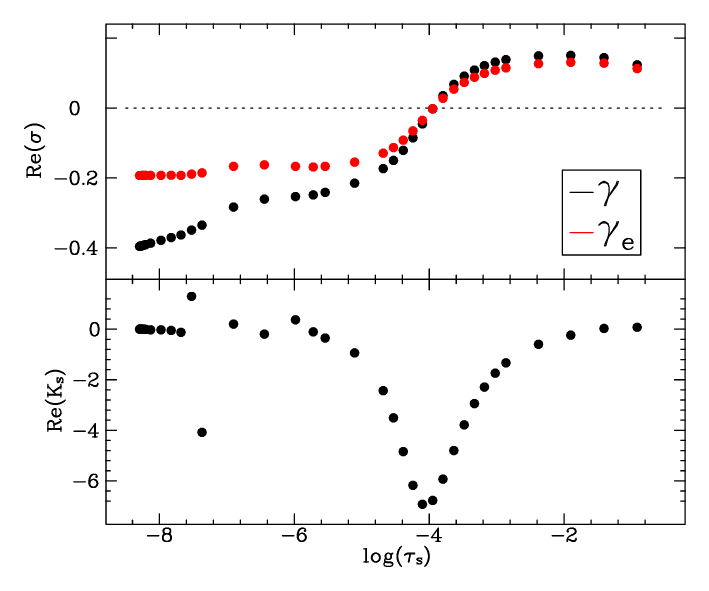}
	\FigCap{Upper panel - the dependence of excitation rate $\gamma$ on the optical depth at the outer boundary for the post-AGB envelope mode while keeping the inner boundary fixed; red - the effective excitation rate $\gamma_e=\Re(\sigma_e)$. Lower panel - the dependence of the corresponding real part of frequency sensitivity, $\Re(K_{\rm s})$. The excitation rate decreases with the decrease of surface density, while the sensitivity approaches zero at very small $\tau_s$.}
	\label{fig:Fig5}
\end{figure} 

\begin{figure}[htb]
	\includegraphics{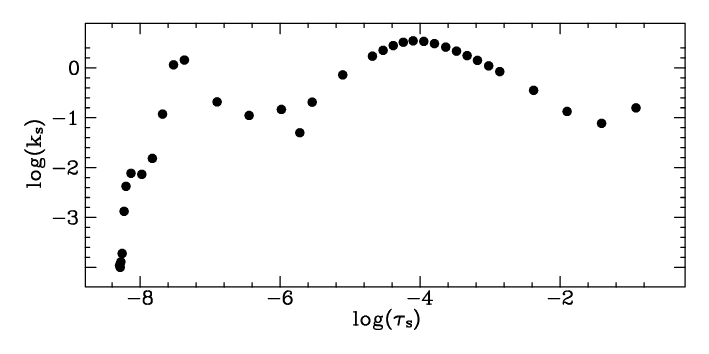}
	\FigCap{The dependence of the relative sensitivity of eigenfrequency, $\log(k_s)$, on the adopted surface density determining the optical depth 
		at the outer boundary. The sensitivity becomes small for models with surface density less than $~10^{-18} {\rm g/cm^3}$, and for models with $\tau_s\sim 10^{-8}$ the eigenfrequency becomes insensitive to the infinitesimal changes to the outer boundary.}
	\label{fig:Fig6}
\end{figure} 

The excitation rate of the fundamental mode for the sequence of models is shown in \mFig{Fig5}, in a diagram similar to \mFig{Fig4}. It may be seen that the real part of surface sensitivity $\Re(K_s)$ shows fluctuations in the model sequence at the same surface $\tau_s$ as does the imaginary part shown in \mFig{Fig4}. Fundamental mode restructuring within the progressively increasing atmosphere leads thus to fluctuations in the $K_s$ sensitivity. 

As may be seen from \mFig{Fig5} near $\log(\tau_s)\approx -4$ the mode becomes stable. The transition to damping is accompanied by substantial changes in the atmospheric eigenfunction structure.

The relative sensitivity $k_s$ given by \mEq{ksmall} is shown in \mFig{Fig6} for the same mode. The $k_s$ starts to decrease near $\tau_s\sim 10^{-7}$ and becomes small $\sim 10^{-3}$ for $\tau_s<10^{-8}$. It thus follows that the eigenfrequency for the analyzed fundamental mode  becomes insensitive to the placement of outer boundary only when the boundary is placed at very low optical depths. 

From both \mFig{Fig3} and \mFig{Fig6} it follows that the eigenfrequency is sensitive to the placement of the boundaries of pulsation region. Those boundaries need to be placed in regions where the relative sensitivity $k\ll 1$ to obtain stable eigenfrequency.

\subsection{Comparison of boundary and structural sensitivities}
\begin{figure}[htb]
	\includegraphics{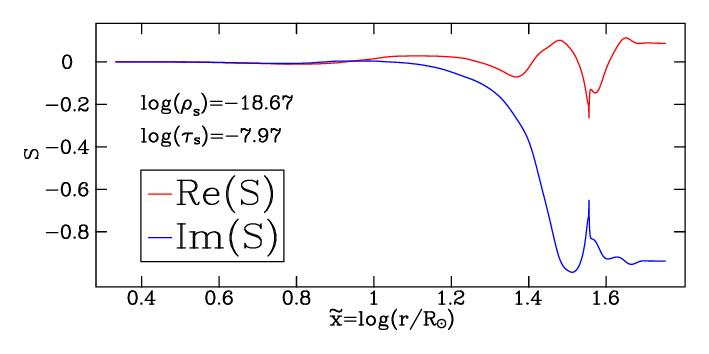}
	\FigCap{The eigenfrequency sensitivity $S$ for a post-AGB model with surface density of $\log(\rho_s)=-18.67$, which corresponds to surface optical depth of $\tau_s\approx 10^{-8}$. The eigenfrequency is nearly independent to the prescribed local scaling perturbations of the pulsation matrix $\BM$ deep in the envelope for $\tilde{x}<0.8$ and in the atmosphere for $\tilde{x}>1.7$.}
	\label{fig:Fig7}
\end{figure}

In Zalewski (2026h) we have introduced the eigenfrequency sensitivity $K_M$ which measures how much the eigenfrequency is affected by a change applied to the underlying model at a given radius by considering the effects of infinitesimal perturbations of the pulsation matrix $\BM$. The cumulative probe $S(x)$ is an integral of $K_M$ from the bottom boundary to a given radius. In \mFig{Fig7} we show the real and imaginary parts of $S$ for the fundamental mode in a post-AGB envelope model with surface density of $\log(\rho_s)=-18.67$ and $\log(\tau_s)=-7.97$. 

From \mFig{Fig7} it is seen that the eigenfrequency dependence on infinitesimal changes in the underlying model occurring below $\tilde{x}=\log(r/R_\odot)\approx 0.8$ is low. Both the $\Re{S}$ and $\Im{S}$ are flat in this range. The real part of $S$ gives the excitation rate sensitivity, while the imaginary part that of the pulsation frequency ($\nu$). This behavior may be compared with the sensitivity to the placement of the inner boundary. For this mode and model the $\Im(K_b)\approx -0.001$ while $\Re(K_b)\approx -0.003$. So both the $S(x)$ as well as $K_b$ show that the mode eigenfrequency is stable with respect to both inner boundary placement and small perturbations to the pulsation matrix, thus indirectly to the envelope model in those regions. This may be expected from the analysis presented in the section on inner boundary sensitivity, as the sensitivity $S$ shown in \mFig{Fig7} is for a pulsation mode of a model with very low surface optical thickness and the inner boundary placed at $\tilde{x_b}=0.33$. 
	
The two diagnostics provide complementary information. The probe $S(x)$ describes the response to prescribed perturbations of the pulsation matrix within the integration interval, whereas $K_b$ directly measures the response to displacement of the inner boundary. A nearly constant $S(x)$ near the boundary does not by itself imply that the eigenfrequency is insensitive to boundary displacement.

The sensitivity probe $S$ becomes flat also in the outermost regions of the model envelope, as may be seen from \mFig{Fig7}. Both the real and imaginary parts of $S$ stabilize, indicating that the eigenfrequency responds weakly to the prescribed matrix $M$ perturbations in these regions when the outer boundary is placed far out in the atmosphere at $\log(\rho_s)\approx -18.7$, $\tau_s\sim 10^{-8}$. The values of the $K_s$, for this model and for the analyzed mode are $\Re(K_s)\approx -0.02$ and $\Im(K_s)\approx 0.002$. From \mFig{Fig4} for the $\Im(K_s)$ and \mFig{Fig5} for the $\Re(K_s)$ it can be seen that for $\tau_s<10^{-8}$ the eigenfrequency sensitivity to outer boundary placement becomes small. The combined diagnostics may thus be used to identify boundary placements for which the eigenfrequency responds weakly both to infinitesimal boundary displacements and to the prescribed perturbations of the pulsation matrix in adjacent regions.

From \mFig{Fig3} and \mFig{Fig6} for $\log(k_b)$ and $\log(k_s)$ respectively it is seen that these quantities are particularly suitable indicators for deciding on the boundary placement.

The plots of the form of \mFig{Fig7} combined with relative sensitivity of eigenfrequency ($\log(k_e)$) to the placement of the inner or outer boundaries may be used to verify that the inner and outer boundaries of the pulsation region are placed so as not to affect the eigenfrequency.

\subsection{Outer-boundary sensitivity of eigenfrequencies in a beat Cepheid model}
The beat Cepheid model has substantially lower $L/M\simeq577 L_\odot/M_\odot$ compared to about $~3400$ for the post-AGB model. This enables to examine whether the boundary sensitivity of the eigenfrequency occurs also in a less nonadiabatic model. Buchler investigated the dependence of pulsation periods and their ratio on the depth of envelope truncation (his Section 3 and Fig. 3) and found substantial changes in the pulsation periods with the depth of the inner boundary. Smolec and Moskalik (2010) also emphasized the importance of envelope depth and interior resolution for overtone periods.

For the beat Cepheid model we have placed the inner boundary at a fixed temperature $\log(T_b)\approx 5.3$ and used the probe $S$, which determines the sensitivity of eigenfrequency  to internal envelope structure, to verify that near the inner boundary $S$ becomes nearly constant. We find that for the fundamental mode $S$ becomes nearly constant there, while for 1-ov mode the $S$ decreases but retains variability near the inner boundary. Our code (Zalewski 2026b) is designed for highly nonadiabatic envelopes. The present integration method does not allow us to extend these lower $L/M$ pulsation calculations to the depths used by Buchler (2008). The inner boundary selector admitting a propagating wave at the inner boundary (Zalewski 2026a) was used to enable truncation of the modes. With the adopted inner boundary placement the relative sensitivity is $\log(k_b)\sim-1$ for the fundamental mode and $\sim 0$ for the first overtone, in both cases indicating that the boundary should be placed deeper for the eigenfrequency to cease to be inner boundary dependent. We will therefore not attempt to compute period ratio sensitivity but will focus on the examination of the sensitivity of both eigenfrequencies to the placement of the outer boundary.

\begin{figure}[htb]
	\includegraphics{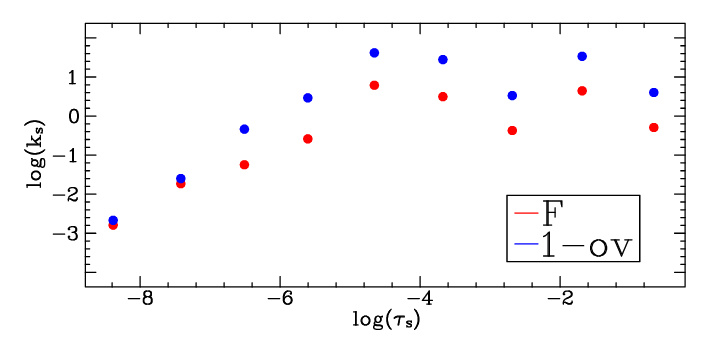}
	\FigCap{The dependence of the relative sensitivity of eigenfrequency, $\log(k_s)$, on the optical depth 
		at the outer boundary for the fundamental and first overtone modes. The sensitivity to outer boundary placement starts to decrease for $\tau_s<10^{-5}$, which corresponds to surface density $\rho_s\sim 3\cdot 10^{-15} {\rm g/cm^3}$. }
	\label{fig:Fig8}
\end{figure} 

We have computed fundamental and first overtone eigenfrequencies for a sequence of envelopes parametrized by surface density ranging from $\rho_s=10^{-10}$ to $10^{-18} {\rm g/cm^3}$. In \mFig{Fig8} the relative sensitivity of the eigenfrequency at the outer boundary is shown.

From \mFig{Fig8} it is seen that in order for the eigenfrequencies to become insensitive to outer boundary placement it should be placed at $\tau_s\ll 10^{-5}$, corresponding to outermost layer densities $\ll 10^{-15} {\rm g/cm^3}$. This value of the estimated surface density needed to obtain insensitivity of the eigenfrequencies to the outer boundary placement may be compared to the values of $\sim 10^{-10} {\rm g/cm^3}$ used by Buchler (2008). For $\rho_s=10^{-10} {\rm g/cm^3}$ from our calculations it follows that $\log(k_s)\sim 0$ for both modes indicating still substantial sensitivity. Although outer-boundary sensitivity is also found in the post-AGB calculations discussed above, its magnitude in the present beat Cepheid calculations may be influenced by the shallow inner boundary. The quantitative results, including the surface depth at which this sensitivity becomes small, therefore require verification with pulsation calculations extending deeper into the envelope.

\section{Conclusions}
We have derived a formulation enabling computation of eigenfrequency response to infinitesimal boundary displacements for general boundary conditions, as specified by \mEq{dsigmadx} and for the relative eigenfrequency sensitivity by \mEq{ksmall}. We also provide formulae for the case of specialized forms of boundary conditions based on local dispersion relation formulation. For boundary conditions defined through eigenvectors of the local dispersion relation, we derive explicit analytic expressions for the required derivatives of the boundary matrices.

Using post-AGB envelope models we have shown how the sensitivity of the eigenfrequency depends on the placement of the inner boundary, as shown in \mFig{Fig3} as well as on the placement of the outer boundary, visible in \mFig{Fig6}. The relative sensitivity $k$ given in \mEq{ksmall} is particularly useful in the determination of the boundary placement. The boundary sensitivity quantities $K$ of \mEq{dsigmadx} allow us to examine separately the sensitivity to boundary placement of the excitation rate ($\gamma$) and of the pulsation frequency ($\nu$).

We have also compared the boundary sensitivities with the probe $S(x)$ introduced in Zalewski (2026h), which measures the eigenfrequency response to prescribed scaling of the pulsation matrix $\BM$. For the analyzed mode, \mFig{Fig7} shows weak sensitivity to these perturbations near the boundaries. Together, the probes provide complementary information about the response to perturbations of pulsation matrix within the pulsation region and to displacement of its boundaries, and may assist in choosing the extent of that region.

We have also examined a lower $L/M$ model, suitable for a beat Cepheid. For beat Cepheids Buchler (2008) examined the inner boundary dependence of the pulsation periods. We have found that our truncated envelope calculations additionally exhibit outer boundary sensitivity (\mFig{Fig8}). The magnitude of this surface sensitivity, and the depth at which it becomes small, require verification with pulsation calculations extending deeper into the envelope.

With the sensitivity probes described in the present article the computed eigenmode supplies a local boundary sensitivity diagnostic without requiring another eigenmode calculation at a displaced boundary. Together with weak sensitivity to boundary displacement, a nearly constant $S(x)$ near the boundaries provides additional evidence that the computed eigenfrequency is robust against the tested changes in the termination and adjacent layers of the pulsation region.

\end{document}